\documentclass[letterpaper,journal]{IEEEtran}

\usepackage{amsmath,amssymb,amsfonts}
\usepackage{amsthm}
\usepackage{array}
\usepackage{booktabs}
\usepackage{graphicx}
\usepackage[caption=false,font=footnotesize]{subfig}
\usepackage{cite}
\usepackage{url}
\usepackage{stfloats}
\usepackage{placeins}
\usepackage{enumitem}

\usepackage{xcolor}
\usepackage[
  colorlinks=true,
  linkcolor=blue,
  citecolor=blue,
  urlcolor=blue
]{hyperref}

\providecommand{\DL}{\mathrm{DL}}
\providecommand{\UL}{\mathrm{UL}}

\newcommand{\figref}[1]{Fig.~\ref{#1}}

\newcommand{\secref}[1]{Section~\ref{#1}}
\graphicspath{{figures/}}
\newtheoremstyle{ieeeplain}{1pt}{1pt}{\itshape}{\parindent}{\bfseries}{.}{5pt}{}
\theoremstyle{ieeeplain}
\newtheorem{remark}{Remark}
\graphicspath{{figures/}}
\title{OpenSat-RAN: A Unified Dual-Mode Satellite Open RAN for NR-NTN and Legacy Direct-to-Cell Access}

\author{Jun Liang, Yafei Wang, Tianhao Fang, Wenjin Wang,~\IEEEmembership{Member, IEEE}, \\Xiaodong Xu, Xiaofan Xu, Rui Ding, Zhili Sun,~\IEEEmembership{Senior Member, IEEE}, \\Symeon Chatzinotas,~\IEEEmembership{Fellow, IEEE}, and Bj{\"o}rn~Ottersten,~\IEEEmembership{Fellow, IEEE}%
\thanks{Manuscript received xxx. (Corresponding author: Wenjin Wang.)}%
\thanks{Jun Liang, Yafei Wang, Tianhao Fang, and Wenjin Wang are with the National Mobile Communications Research Laboratory, Southeast University, Nanjing 210096, China, and also with Purple Mountain Laboratories, Nanjing 211100, China (e-mail: \{jun\_liang, wangyf, tienhfang, wangwj\}@seu.edu.cn).}
\thanks{Xiaodong Xu is with the China Mobile Research Institute, Beijing 100032, China (e-mail: xuxiaodong@chinamobile.com).}%
\thanks{Xiaofan Xu is with Shanghai Satellite Network Research Institute Company Ltd., Shanghai 200120, China, also with the State Key Laboratory of Satellite Network, Shanghai 200120, China, and also with the Key Laboratory of Satellite Network, Shanghai 200120, China (e-mail: xuxf@chinasatnet.com.cn).}%
\thanks{Rui Ding is with China Satellite Network Group Company Ltd., Beijing 100029, China (e-mail: greatdn@qq.com).}%
\thanks{Zhili Sun is with the Institute of Communication Systems, University of Surrey, GU2 7XH Guildford, U.K. (e-mail: z.sun@surrey.ac.uk).}%
\thanks{Symeon Chatzinotas and Bj{\"o}rn Ottersten are with the Interdisciplinary Centre for Security, Reliability and Trust (SnT), University of Luxembourg, L-1855 Luxembourg, Luxembourg (e-mail: \{symeon.chatzinotas, bjorn.ottersten\}@uni.lu).}}

\begin{document}
\bstctlcite{IEEEtranBSTcontrol}
\maketitle
\begin{abstract}
New Radio non-terrestrial network (NR-NTN) access and legacy direct-to-cell (D2C) service provide two paths to handheld satellite connectivity, but their distinct protocol stacks and timing assumptions create separate payload chains and duplicate lower-layer resources.
To address this issue, we propose a novel OpenSat-RAN method to integrate these two modes on a shared satellite platform through a unified transmission framework. Within a dual-mode transmission analysis, we characterize frequency-dependent beam scaling over the common array, establish a user-level synchronization mechanism, define mode-specific reference points and timing and frequency compensation, and derive feasibility conditions for scheduling on shared hardware and dual-mode random access. 
Based on this analysis, we design OpenSat-RAN to decouple mode-specific upper-layer protocol and scheduling functions from shared lower-layer baseband and radio processing, enabling both modes to pool processing and radio resources.
Building on this architecture, we implement a hardware prototype with a dual-mode testbed. 
Experiments validate reference point timing, mode-specific frequency compensation, legacy D2C initial access, and direct radio-frequency transmission, while demonstrating concurrent end-to-end data transmission. During concurrent operation, legacy D2C and NR-NTN achieve approximately 18 and 22~Mbps, respectively. The shared compute pool approaches ideal sharing, while the estimated prototype cost is 49\% lower than that of a mode-dedicated implementation.
\end{abstract}

\begin{IEEEkeywords}
Direct-to-cell (D2C), hardware prototype, New Radio non-terrestrial network (NR-NTN), O-RAN, satellite RAN.
\end{IEEEkeywords}

\vspace{-2mm}
\section{Introduction}
\label{sec:introduction}
\vspace{-1mm}

Providing global communication services to handheld terminals through direct satellite access is expected to become an important capability of future mobile communication systems~\cite{Wang2025MobileSatelliteInternet,GarciaCabeza2026D2C,Liu2026D2C}. Achieving this capability from low Earth orbit (LEO) platforms requires an adequate link budget, which cannot be satisfied by handheld terminals independently due to their limited transmit power and antenna gain. To address this deficit, satellite payloads can be equipped with large-aperture phased arrays, where beamforming is used to form high-gain directional beams that compensate for the link budget shortfall~\cite{Wang2026DistributedPrecoding}. Furthermore, digital beamforming can support spatial reuse. These capabilities make direct satellite access feasible for handheld terminals, while terminal capabilities and spectrum regimes shape its practical realization.

Satellite direct-to-handheld terminal access is currently pursued through two routes, namely New Radio non-terrestrial network (NR-NTN) and legacy direct-to-cell (D2C). NR-NTN relies on NTN-capable user equipment (UE) and extends NR to accommodate satellite propagation conditions~\cite{3GPP2026TS38300,3GPP2026TS38331}. In contrast, legacy D2C serves conventional cellular UEs that lack NTN capabilities, with the satellite payload compensating for satellite-induced delay and Doppler to enable satellite communication~\cite{GarciaCabeza2026D2C,Liu2026D2C}. This distinction in terminal capability also extends to spectrum use, with NR-NTN typically operating in dedicated NTN spectrum to mitigate interference with terrestrial cellular networks, whereas legacy D2C relies on licensed terrestrial cellular bands supported by conventional UEs~\cite{FCC2024SCS}. Consequently, NR-NTN and legacy D2C retain distinct access procedures, compensation arrangements, and operating bands, even though both depend on satellite infrastructure.

Although NR-NTN and legacy D2C serve different terminal populations and operate in different spectrum bands, both rely on satellite payloads to provide communication services. Implementing the two modes separately would require duplicate payload resources and prevent capacity from being reallocated between the modes. Regenerative processing allows baseband processing and radio-frequency (RF) operations to be executed onboard, enabling a common payload to support both modes~\cite{Bhandari2024LEOResource}. We therefore investigate whether both modes can share payload resources while retaining their respective protocol stacks, scheduling functions, and mode-specific compensation mechanisms. Such integration allows services to share payload, platform, and launch costs while enabling processing and beam capacity to be reassigned as service demand shifts between NR-NTN and legacy D2C terminals over time.

To this end, the radio access network (RAN) architecture should coordinate shared onboard resources with mode-specific functions. Although NR-NTN and legacy D2C can share an antenna array and beamforming network, their different carrier bands necessitate mode-specific beamforming and RF configurations to satisfy their respective link budget constraints. Moreover, the two modes may differ in delay and Doppler compensation, scheduling procedures, and numerology, thereby imposing distinct processing and timing requirements. Accordingly, accommodating these heterogeneous requirements within a shared payload calls for a flexible and programmable RAN architecture.

\begin{table*}[t]
  \caption{Comparison of OpenSat-RAN with representative research directions.}
  \label{tab:tb001}
  \centering
  \footnotesize
  \renewcommand{\arraystretch}{1.20}
  \setlength{\tabcolsep}{4.0pt}
  \begin{tabular}{
    >{\raggedright\arraybackslash}m{0.145\textwidth}
    >{\raggedright\arraybackslash}m{0.175\textwidth}
    >{\raggedright\arraybackslash}m{0.22\textwidth}
    >{\raggedright\arraybackslash}m{0.185\textwidth}
    >{\raggedright\arraybackslash}m{0.185\textwidth}}
    \toprule
    \multicolumn{1}{l}{\bfseries Research direction} &
    \multicolumn{1}{l}{\bfseries Supported UE type} &
    \multicolumn{1}{l}{\bfseries Key technical features} &
    \multicolumn{1}{l}{\bfseries Supported access modes} &
    \multicolumn{1}{l}{\bfseries Validation level} \\
    \midrule
    NR-NTN &
    NTN-capable UEs &
    UE-side timing and frequency precompensation~\cite{3GPP2026TS38300,3GPP2026TS38331} &
    NR-NTN &
    Testbed validation and field trials~\cite{Volk2022FieldTrial,Volk2024OAI5GNTN,Kumar2025GEOOAI,Keefe2024Regenerative} \\
    \addlinespace[3pt]
    Legacy D2C &
    Conventional cellular UEs &
    Satellite-side timing and frequency compensation &
    Legacy D2C &
    Field trials and deployments~\cite{GarciaCabeza2026D2C,Liu2026D2C,Liu2024DemocratizingD2C,Starlink2025D2CService} \\
    \addlinespace[3pt]
    O-RAN for NTN &
    NTN-capable UEs &
    Disaggregated RAN functions and programmable control &
    NR-NTN &
    Architecture-level evaluation~\cite{ORAN2025NTN,Baranda2025ORANNTN,Baena2026SpaceORAN} \\
    \addlinespace[3pt]
    O-RAN for TN &
    Conventional cellular UEs &
    Baseband pooling and open interfaces &
    Terrestrial cellular &
    End-to-end multi-vendor testbed validation~\cite{Villa2025X5G,Bonati2025FiveGCT,Huang2024ORANValidation} \\
    \addlinespace[3pt]
    \textbf{OpenSat-RAN} &
    NTN-capable and conventional cellular UEs &
    Dual-mode functional split and lower-layer resource pooling &
    NR-NTN + legacy D2C &
    End-to-end dual-mode hardware validation with concurrent UEs \\
    \bottomrule
  \end{tabular}
  \vspace{-3mm}
\end{table*}

The open interfaces of Open RAN (O-RAN) enable different RAN functions to be deployed and updated independently, which meets the requirement for a unified payload to support the independent evolution of mode-specific functions and the sharing of lower-layer resources, thereby providing a feasible path toward the unified payload~\cite{ETSI2026ORANArchitecture,Polese2024OpenRAN}. This flexibility has motivated extensive O-RAN research and implementation across both terrestrial networks (TNs)~\cite{Chen2024OM3,Kak2025HexRAN,Hoffmann2024ORANxApps,Villa2025X5G,Bonati2025FiveGCT,Huang2024ORANValidation} and NTNs~\cite{ORAN2025NTN,Baranda2025ORANNTN,Baena2026SpaceORAN}. In terrestrial systems, existing studies have explored O-RAN from architectural, control, and system-level perspectives. To overcome the limitations of isolated per-cell processing, ~\cite{Chen2024OM3} leverages centralized O-RAN Distributed Unit (O-DU) processing for coordinated multi-cell scheduling and beamforming, demonstrating the potential of O-RAN for cross-cell resource coordination. At the architectural level, HexRAN develops a composable O-RAN-native architecture to enhance base station flexibility, enabling more agile reconfiguration and customization of RAN functions~\cite{Kak2025HexRAN}. Building on such architectural flexibility, existing studies on xApps focus on controlling the RAN through the RAN Intelligent Controller (RIC) and reveal the feasibility and practical constraints of introducing programmable control through open interfaces~\cite{Hoffmann2024ORANxApps}. Furthermore, X5G addresses the challenge of integrating heterogeneous O-RAN components by building a multi-vendor end-to-end testbed, demonstrating their interoperability in an operational end-to-end network~\cite{Villa2025X5G}. As the integration of multiple O-RAN components increases deployment and testing complexity, 5G-CT automates network deployment, reconfiguration, and over-the-air testing through cloud-native workflows, enabling repeatable end-to-end experimentation~\cite{Bonati2025FiveGCT}. To further examine O-RAN under practical deployment conditions, Open Fronthaul, cloud platforms, and intelligent controllers are evaluated in representative network scenarios, providing experimental evidence for the practical feasibility of these O-RAN components~\cite{Huang2024ORANValidation}. 

Extending O-RAN to NTN introduces additional challenges because the placement of RAN functions and control entities across satellite and ground infrastructure should account for processing and latency constraints. Against this backdrop, the O-RAN Alliance investigates alternative O-RAN functional distributions between satellite and ground infrastructure, identifying deployment options and their requirements for O-RAN-based NTN~\cite{ORAN2025NTN}. Building on these alternative deployment options, \cite{Baranda2025ORANNTN} analyze the placement of RAN functions and RIC entities across the space and ground segments, clarifying the associated tradeoffs in latency, performance, and network autonomy. To address the latency-sensitive control requirements of dynamic satellite networks, Space-O-RAN deploys distributed Space-RICs in a hierarchical control architecture, demonstrating that time-sensitive control can be supported in the space segment while non-real-time functions can be offloaded to the ground~\cite{Baena2026SpaceORAN}. Collectively, these studies establish O-RAN as a flexible and programmable RAN framework applicable to both TNs and NTNs.

\begin{figure}[t]
  \centering
  \includegraphics[width=\columnwidth,trim=300bp 194bp 670bp 24bp,clip]{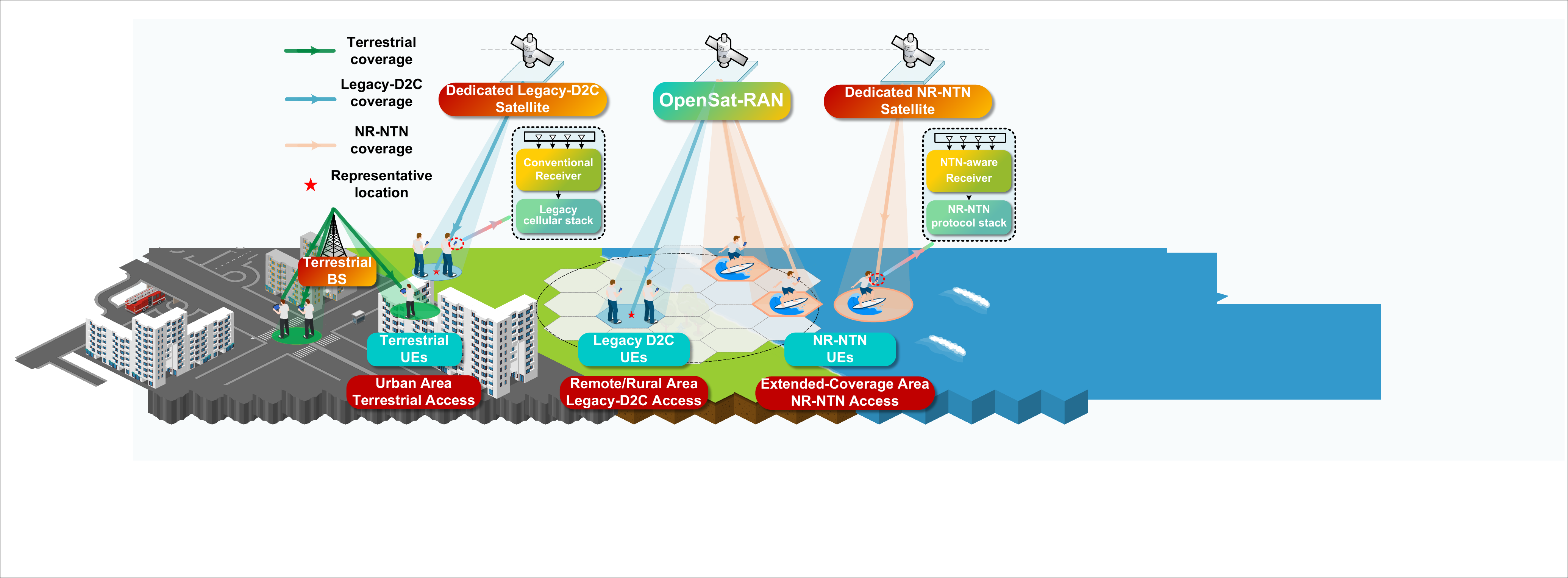}
  \caption{Dual-mode satellite RAN service scenario.}
  \label{fig:fg001}
  \vspace{-5mm}
\end{figure}

Nevertheless, as summarized in Table~\ref{tab:tb001}, existing O-RAN studies have primarily focused on terrestrial deployments or NTN architectures, without considering the joint support of NR-NTN and legacy D2C on a common satellite platform. Consequently, how to use O-RAN to support both modes while enabling flexible sharing of onboard processing and radio resources remains unexplored. To address this gap, we propose OpenSat-RAN, an O-RAN-aligned architecture for the dual-mode satellite RAN scenario shown in \figref{fig:fg001}, enabling NR-NTN and legacy D2C to operate on a common satellite platform with shared resources. The main contributions are summarized as follows.

\begin{itemize}[nosep]
  \item We develop a unified dual-mode transmission framework for NR-NTN and legacy D2C. The framework provides a common spatial representation and a unified signal model with mode-dependent timing and frequency compensation to accommodate the distinct UE capabilities and transmission behaviors of the two modes. We further introduce a unified scheduling model that captures the mode-dependent hardware execution times and provides a common time basis for cross-mode scheduling. Overall, the proposed framework establishes the analytical basis for concurrent NR-NTN and legacy D2C operation over shared onboard processing and radio resources.

  \item We derive a functional split and propose the OpenSat-RAN architecture for shared dual-mode operation. The functional split separates mode-specific protocol and scheduling functions from the shared lower layer, preserving independent upper-layer paths while enabling lower-layer resource pooling across the two modes. OpenSat-RAN realizes this split by assigning a separate O-RAN Central Unit (O-CU) and O-DU High to each mode while sharing the O-DU Low and O-RAN Radio Unit (O-RU) across the two modes. Within this architecture, cross-mode coordination reallocates beam resources according to the traffic loads of the two modes, enabling the available beam capacity to follow changes in service demand. The separation between the Shared O-DU Low and Shared O-RU further allows baseband-processing and RF resources to be dimensioned independently.

  \item We implement and validate OpenSat-RAN on an end-to-end dual-mode hardware prototype. The prototype supports four spatial streams over a common 32-channel transmit/receive (TR) antenna array and enables concurrent end-to-end operation of NR-NTN and legacy D2C on the same hardware platform. Experiments validate the mode-specific timing and frequency processing and legacy D2C access, and further demonstrate concurrent end-to-end operation of NR-NTN and legacy D2C. The results show that lower-layer resource sharing preserves independent operation of the two modes while enabling effective resource pooling. The shared compute pool approaches ideal sharing, and the unified implementation reduces the estimated prototype cost by approximately 49\% compared with a mode-dedicated design.
\end{itemize}

The remainder of the paper is organized as follows. Section~\ref{sec:transmission_model} develops the unified dual-mode transmission framework for NR-NTN and legacy D2C. Section~\ref{sec:architecture} derives the functional split and presents the OpenSat-RAN architecture and its interface contracts. Sections~\ref{sec:prototype} and~\ref{sec:evaluation} present the hardware prototype and experimental evaluation, respectively. Finally, Section~\ref{sec:conclusion} concludes the paper.

\section{Unified Dual-Mode Transmission Modeling and Mechanism Design}
\label{sec:transmission_model}

To determine how NR-NTN and legacy D2C can share transmission resources on a common satellite platform, this section establishes a unified analytical framework across the spatial, timing, frequency, and scheduling dimensions. We first characterize frequency-dependent beam-position scaling over a common array and develop a unified user-level synchronization model. We then determine the reference points and compensation configurations of the two modes, develop representative-location-based beam-level compensation for legacy D2C, and derive its physical-layer (PHY) feasibility conditions. Finally, we map the asynchronous payload execution intervals of both modes to unified scheduling intervals, formulate the concurrent-beam constraint, and analyze the medium access control (MAC) timing requirements for dual-mode random access.

\vspace{-1mm}
\subsection{Beam Position Scaling over a Common Array}
\label{subsec:beam_gate}
\vspace{-1mm}

We consider a LEO satellite equipped with a regenerative payload and supporting both NR-NTN and legacy D2C. The two modes use a common uniform planar array (UPA) with \(N_x\times N_y\) elements. Let \(m\in\mathcal M=\{\mathrm N,\mathrm D\}\) index the access mode, with \(\mathrm N\) for NR-NTN and \(\mathrm D\) for legacy D2C. The transmission direction is indexed by \(\beta\in\mathcal B=\{\DL,\UL\}\), where \(\DL\) indicates downlink and \(\UL\) indicates uplink. Let \(f_m^\beta\) denote the carrier frequency of mode \(m\) in direction \(\beta\). 
Because the common array must avoid grating lobes over the visible region at all supported carrier frequencies, we design its element spacing according to the shortest wavelength among all mode and direction (UL and DL) combinations as follows
\begin{equation}
f_{\mathrm{des}}
=
\max_{m\in\mathcal M,\,\beta\in\mathcal B} f_m^\beta,
\qquad
d_a
=
{c}/{2f_{\mathrm{des}}},
\label{eq:ch2_aperture_design}
\end{equation}
where \(f_{\mathrm{des}}\) is the design frequency, \(d_a\) is the common element spacing, and \(c\) is the speed of light. For a fixed aperture employing a Dolph-Chebyshev element-amplitude weighting vector, the near-boresight half-power ground radius scales approximately with \(1/f_m^\beta\)~\cite{Stegen1953Tschebyscheff,Chang2005SatelliteCapacity}. Consequently, the half-power ground radius of the legacy D2C
beam is approximately \(f_{\mathrm{N}}^\beta/f_{\mathrm{D}}^\beta\)
times that of the NR-NTN beam.
This shows that, for a fixed aperture and taper, the relative beam sizes of the two modes are governed by their carrier-frequency ratio. The farther this ratio is from unity, the larger the difference between their beam footprints. Let \(\mathcal L_m\) denote the beam-position set of mode \(m\), with \(\ell\in\mathcal L_m\) indexing a beam position. When the ratio is close to 1, the two modes can adopt common beam positions, in which case \(\mathcal L_{\mathrm N}=\mathcal L_{\mathrm D}\triangleq\mathcal L\).

\subsection{Unified User-Level Synchronization Mechanism}
\label{subsec:signal_reference}

For each mode \(m\), the following analysis considers a given beam position \(\ell\in\mathcal L_m\) and slot \(q\). To simplify the notation, the indices \(\ell\) and \(q\) are omitted throughout this subsection. 

\subsubsection{Unified Signal Model}
Consider a terminal \(k\in\mathcal K_m\) served by mode \(m\) at the considered beam position during slot \(q\). Let \(T_m\) denote the start time of the considered slot in mode \(m\), and let \(s_{m,k}^{\beta}(\cdot)\) denote the transmitted complex-baseband slot waveform. The processed baseband signal at the receiver is

\begin{equation}
\begin{aligned}
\widetilde y_{m,k}^{\beta}(t)
&\textstyle=
\widetilde g_{m,k}^{\beta}
s_{m,k}^{\beta}(t-T_m+\varepsilon_{m,k}^{\beta,t})\\
&\quad\times
e^{-\mathrm j2\pi\varepsilon_{m,k}^{\beta,\nu}(t-T_m)}
+\widetilde z_{m,k}^{\beta}(t),
\end{aligned}
\label{eq:ch2_processed_signal}
\end{equation}
where \(\widetilde g_{m,k}^{\beta}\) and \(\widetilde z_{m,k}^{\beta}(t)\) denote the effective complex gain and noise after processing. Denote the one-way delay and Doppler shift by \(\tau_{m,k}^{\beta}\) and \(\nu_{m,k}^{\beta}\), respectively. The resulting user-level timing and frequency compensation errors are
\begin{subequations}
\label{eq:ch2_user_errors}
\begin{align}
\varepsilon_{m,k}^{\beta,t}
&=
t_{m,k}^{\beta,\mathrm{rx}}
-
(t_{m,k}^{\beta,\mathrm{tx}}+\tau_{m,k}^{\beta}),
\label{eq:ch2_user_timing_error}\\
\varepsilon_{m,k}^{\beta,\nu}
&=
\widehat\nu_{m,k}^{\beta,\mathrm{rx}}
-
(\nu_{m,k}^{\beta}-\widehat\nu_{m,k}^{\beta,\mathrm{tx}}),
\label{eq:ch2_user_frequency_error}
\end{align}
\end{subequations}
where \(t_{m,k}^{\beta,\mathrm{tx}}\) and \(t_{m,k}^{\beta,\mathrm{rx}}\) denote the start of slot transmission and the local start of the slot processing window at the receiver, respectively. \(\widehat\nu_{m,k}^{\beta,\mathrm{tx}}\) and \(\widehat\nu_{m,k}^{\beta,\mathrm{rx}}\) denote the frequency precompensation applied at the transmitter and the frequency correction applied at the receiver, respectively.

\subsubsection{Reference Point and Compensation Mechanism}
To specify consistently how these errors in \eqref{eq:ch2_user_errors} are controlled in the system, we adopt the reference point (RP) used in cellular systems, namely, the physical location at which the DL and UL frame-timing relationship is specified~\cite{3GPP2026TS38300,3GPP2026TS38331,3GPP2026TS38213}. The RP establishes the slot-timing and carrier-frequency reference.
When the RP is at the transmitter, the transmitter aligns its local timing and frequency processing with the RP, while the receiver compensates for the propagation delay and Doppler. 
According to~\eqref{eq:ch2_user_errors}, the receiver reduces the two errors by adjusting \(t_{m,k}^{\beta,\mathrm{rx}}\) toward \(t_{m,k}^{\beta,\mathrm{tx}}+\tau_{m,k}^{\beta}\) and \(\widehat\nu_{m,k}^{\beta,\mathrm{rx}}\) toward \(\nu_{m,k}^{\beta}-\widehat\nu_{m,k}^{\beta,\mathrm{tx}}\), respectively.
When the RP is at the receiver, the receiver aligns its local timing and frequency processing with the RP, while the transmitter precompensates for the channel characteristics. 
The transmitter reduces the two errors by adjusting \(t_{m,k}^{\beta,\mathrm{tx}}\) toward \(t_{m,k}^{\beta,\mathrm{rx}}-\tau_{m,k}^{\beta}\) and \(\widehat\nu_{m,k}^{\beta,\mathrm{tx}}\) toward \(\nu_{m,k}^{\beta}-\widehat\nu_{m,k}^{\beta,\mathrm{rx}}\), respectively. Exact alignment makes both errors zero, whereas practical systems need only keep them within the receiver tolerances.

\subsubsection{Dual-Mode Compensation Configurations}
\begin{figure}[!h]
\centering
\includegraphics[width=\columnwidth,trim=1mm 4.5mm 1.5mm 3.5mm,clip]{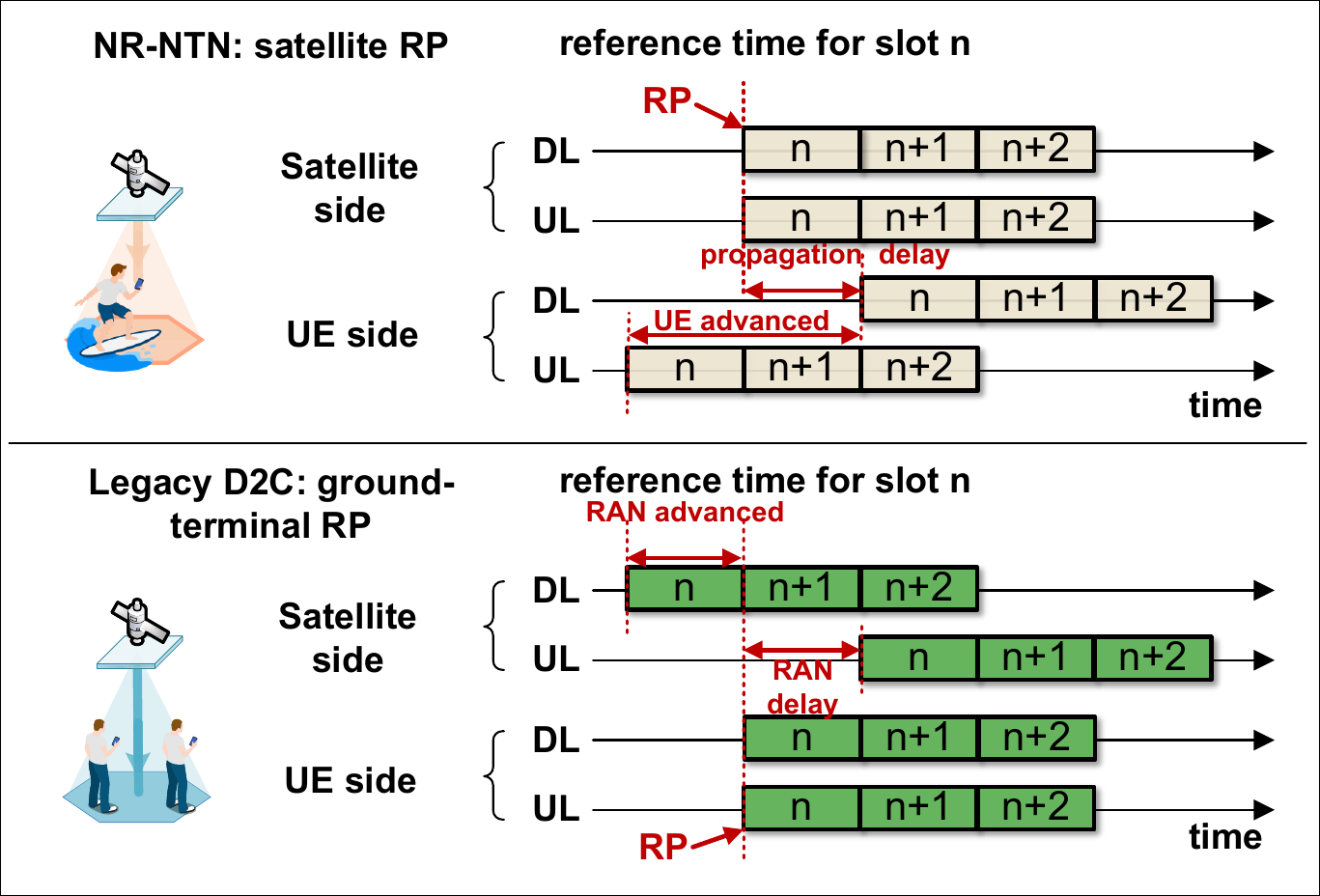}
\caption{Timing relations for NR-NTN around the satellite RP and for legacy D2C around the beam representative location.}
\label{fig:fg003}
\vspace{-7mm}
\end{figure}

UE capabilities determine the RP selection and the allocation of timing and frequency compensation between the transmitter and receiver. NR-NTN UEs support user-specific NTN timing and frequency compensation. The RP is therefore placed at the satellite payload. Accordingly, the UE performs receive-window alignment and frequency correction in the DL and transmit-time advance and frequency precompensation in the UL. The required timing parameters can be obtained from geometry-based delay prediction or network timing commands, while the frequency parameters can be obtained from Doppler prediction and synchronization or reference-signal estimates~\cite{Wang2021LocationBasedTA,Wang2019NearOptimalSync,Zhu2026MultiSatelliteSync}. Timing compensation is implemented by adjusting the transmission start or receive-window start, whereas frequency compensation is implemented through carrier-frequency adjustment or digital phase rotation.
Legacy D2C UEs can compensate timing and frequency offsets only within conventional terrestrial cellular ranges. The RP is therefore placed on the ground-terminal side. Accordingly, the satellite performs transmit-time and frequency precompensation in the DL and receive-window alignment and frequency correction in the UL. The corresponding satellite-side parameters are obtained from the beam-level geometric reference developed in Section~\ref{subsec:reference_compensation} and can be refined for UL reception through synchronization or reference-signal estimates.
The dual-mode compensation configurations are summarized in Table~\ref{tab:tb002}. \figref{fig:fg003} summarizes the two RP choices and their corresponding compensations.

\begin{table}[!h]
\caption{Mode- and Direction-Specific Compensation}
\label{tab:tb002}
\centering
\scriptsize
\setlength{\tabcolsep}{2pt}
\renewcommand{\arraystretch}{1.18}
\begin{tabular}{@{}>{\raggedright\arraybackslash}m{0.12\columnwidth}>{\raggedright\arraybackslash}m{0.15\columnwidth}>{\raggedright\arraybackslash}m{0.33\columnwidth}>{\raggedright\arraybackslash}m{0.35\columnwidth}@{}}
\toprule
\textbf{Mode} & \textbf{Direction} & \textbf{Satellite} & \textbf{UE} \\
\midrule
NR-NTN & DL &
\(\begin{aligned}
t^{\mathrm{tx}}&=T_{\mathrm N}\\
\widehat\nu^{\mathrm{tx}}&=0
\end{aligned}\) &
\(\begin{aligned}
t^{\mathrm{rx}}&=T_{\mathrm N}+\tau_{\mathrm N,k}^{\mathrm{DL}}\\
\widehat\nu^{\mathrm{rx}}&=\nu_{\mathrm N,k}^{\mathrm{DL}}
\end{aligned}\) \\
\addlinespace[1.5pt]
NR-NTN & UL &
\(\begin{aligned}
t^{\mathrm{rx}}&=T_{\mathrm N}\\
\widehat\nu^{\mathrm{rx}}&=0
\end{aligned}\) &
\(\begin{aligned}
t^{\mathrm{tx}}&=T_{\mathrm N}-\tau_{\mathrm N,k}^{\mathrm{UL}}\\
\widehat\nu^{\mathrm{tx}}&=\nu_{\mathrm N,k}^{\mathrm{UL}}
\end{aligned}\) \\
\addlinespace[1.5pt]
Legacy D2C & DL &
\(\begin{aligned}
t^{\mathrm{tx}}&=T_{\mathrm D}-\tau_{\mathrm D,k}^{\mathrm{DL}}\\
\widehat\nu^{\mathrm{tx}}&=\nu_{\mathrm D,k}^{\mathrm{DL}}
\end{aligned}\) &
\(\begin{aligned}
t^{\mathrm{rx}}&=T_{\mathrm D}\\
\widehat\nu^{\mathrm{rx}}&=0
\end{aligned}\) \\
\addlinespace[1.5pt]
Legacy D2C & UL &
\(\begin{aligned}
t^{\mathrm{rx}}&=T_{\mathrm D}+\tau_{\mathrm D,k}^{\mathrm{UL}}\\
\widehat\nu^{\mathrm{rx}}&=\nu_{\mathrm D,k}^{\mathrm{UL}}
\end{aligned}\) &
\(\begin{aligned}
t^{\mathrm{tx}}&=T_{\mathrm D}\\
\widehat\nu^{\mathrm{tx}}&=0
\end{aligned}\) \\
\bottomrule
\end{tabular}
\par\vspace{2pt}
\begin{minipage}{\columnwidth}
\normalfont\scriptsize
\raggedright
\textit{Note:} \(t^{\mathrm{tx}}\) and \(t^{\mathrm{rx}}\) denote the
transmission start time and receive-window start time, respectively;
\(\widehat{\nu}^{\mathrm{tx}}\) and \(\widehat{\nu}^{\mathrm{rx}}\) denote
transmit frequency precompensation and receive frequency correction,
respectively.
\end{minipage}
\par\vspace{-1mm}
\end{table}

  \vspace{-5mm}
\subsection{Beam-Level Compensation Reference and Feasibility Conditions}
\label{subsec:reference_compensation}

Because the satellite payload cannot rely on real-time position information from legacy D2C UEs, the user-specific propagation delay and Doppler required by Table~\ref{tab:tb002} are difficult to obtain. This subsection therefore develops a representative-location-based beam-level compensation method by defining the beam-level reference and intra-beam differences, deriving the feasibility conditions, and constructing the representative location. 
Because the representative location and its propagation parameters vary across beam positions and slots, we restore the omitted beam-position index \(\ell\) and slot index \(q\).

\subsubsection{Beam-Level Reference and Intra-Beam Differences}
For each beam position, we select a representative location whose propagation delay and Doppler serve as the common beam-level compensation reference. Let \(\tau_{m,\ell,q}^{\beta}\) and \(\nu_{m,\ell,q}^{\beta}\) denote its one-way propagation delay and Doppler, respectively. Since each beam position covers a finite ground region, the propagation parameters of actual terminals differ from those at the representative location. We therefore define these differences and their maximum magnitudes within the beam position as
\begin{equation}
\begin{aligned}
\delta_{m,k,\ell,q}^{\beta,t}
&\triangleq
\tau_{m,k,\ell,q}^{\beta}-\tau_{m,\ell,q}^{\beta},
&
\Delta\tau_{m,\ell,q}^{\beta}
&\triangleq
\max_{k\in\mathcal K_{m,\ell,q}}
\left|\delta_{m,k,\ell,q}^{\beta,t}\right|,\\
\delta_{m,k,\ell,q}^{\beta,\nu}
&\triangleq
\nu_{m,k,\ell,q}^{\beta}-\nu_{m,\ell,q}^{\beta},
&
\Delta\nu_{m,\ell,q}^{\beta}
&\triangleq
\max_{k\in\mathcal K_{m,\ell,q}}
\left|\delta_{m,k,\ell,q}^{\beta,\nu}\right|.
\end{aligned}
\label{eq:ch2_intra_beam_differences}
\end{equation}
For legacy D2C under common beam-level processing, substituting \(m=\mathrm D\) into~\eqref{eq:ch2_user_timing_error} and~\eqref{eq:ch2_user_frequency_error} gives \(\varepsilon_{\mathrm D,k,\ell,q}^{\beta,t}=\varepsilon_{\mathrm D,\ell,q}^{\beta,t}-\delta_{\mathrm D,k,\ell,q}^{\beta,t}\) and \(\varepsilon_{\mathrm D,k,\ell,q}^{\beta,\nu}=\varepsilon_{\mathrm D,\ell,q}^{\beta,\nu}-\delta_{\mathrm D,k,\ell,q}^{\beta,\nu}\), where the beam-level compensation errors are defined with respect to the representative location.

\subsubsection{Feasibility Conditions for Beam-Level Compensation}
\label{subsubsec:beam_compensation_feasibility}
To support all legacy D2C terminals under common beam-level processing, the representative location should satisfy the following two conditions:
\begin{subequations}
\label{eq:ch2_representative_location_conditions}
\begin{align}
\text{Cond. 1:}\quad &
\delta_{\mathrm D,k,\ell,q}^{\beta,t}\geq0,
\quad
\forall k\in\mathcal K_{\mathrm D,\ell,q},\ \forall \beta\in\mathcal B,
\label{eq:ch2_nonnegative_delay}\\
\text{Cond. 2:}\quad &
\begin{aligned}
\Delta\nu_{\mathrm D,\ell,q}^{\beta}+E_{\mathrm D,\ell,q}^{\beta,\nu}
&\leq\Delta_\nu^{\max},\\
\Delta\tau_{\mathrm D,\ell,q}^{\beta}+E_{\mathrm D,\ell,q}^{\beta,t}
&\leq\Delta_t^{\max},
\end{aligned}
\ \  \forall \beta\in\mathcal B.
\label{eq:ch2_receiver_tolerances}
\end{align}
\end{subequations}
Condition 1 in~\eqref{eq:ch2_nonnegative_delay} makes the representative location a minimum-delay reference and converts the intra-beam propagation-time uncertainty into a one-sided lag. When the UL receive window is aligned with the arrival from this location, no terminal signal arrives before the window start, and \(0\leq\delta_{\mathrm D,k,\ell,q}^{\mathrm{UL},t}\leq\Delta\tau_{\mathrm D,\ell,q}^{\mathrm{UL}}\).
Condition 2 in~\eqref{eq:ch2_receiver_tolerances} bounds the worst-case beam-level timing and frequency differences after implementation errors. Here, \(E_{\mathrm D,\ell,q}^{\beta,t}\) and \(E_{\mathrm D,\ell,q}^{\beta,\nu}\) account for timing and frequency implementation errors due to reference-parameter estimation, quantization, clock inaccuracy, and compensation actuation. We next determine the tolerances in Condition 2 from the physical-layer requirements of DL synchronization and four-step random access.

For the frequency inequality in Condition 2, \(\Delta_\nu^{\max}\) cannot exceed the frequency-offset ranges supported by three receiver operations: DL carrier synchronization at the UE, detection of the initial physical random access channel (PRACH) preamble (Msg1) at the satellite, and reception and decoding of the Msg3 physical uplink shared channel (PUSCH)~\cite{3GPP2020TS38213Rel15,3GPP2020TS38321Rel15}. Let \(L_{\mathrm{sync}}^\nu\), \(L_{\mathrm{Msg1}}^\nu\), and \(L_{\mathrm{Msg3}}^\nu\) denote the maximum frequency offsets supported by these operations, respectively. The common frequency tolerance therefore satisfies
\begin{equation}
\Delta_\nu^{\max}
\leq
\min\!\left\{
L_{\mathrm{sync}}^\nu,
L_{\mathrm{Msg1}}^\nu,
L_{\mathrm{Msg3}}^\nu
\right\}.
\label{eq:ch2_frequency_tolerance}
\end{equation}
For the timing inequality in Condition 2, the one-way timing error in each direction is bounded by \(\Delta_t^{\max}\). A legacy D2C UE uses the received DL timing as the transmission reference for its initial PRACH preamble (Msg1), while the satellite configures the receive timing according to the representative location. The DL timing error is therefore carried into the Msg1 transmission and adds to the UL timing error at the satellite receiver. By Condition 1, both errors are nonnegative, and the Msg1 arrival-time offset relative to the representative location is bounded by \(2\Delta_t^{\max}\). Let \(u_t\) denote the additional Msg1 timing uncertainty not included in the implementation-error terms, \(g_t\) the timing guard margin, and \(L_{\mathrm{Msg1}}^t\) the maximum arrival-time offset supported by the Msg1 detector. Reliable detection requires \(2\Delta_t^{\max}+u_t+g_t\leq L_{\mathrm{Msg1}}^t\), which is equivalent to
\begin{equation}
\Delta_t^{\max}
\leq
{(L_{\mathrm{Msg1}}^t-u_t-g_t)}/{2}.
\label{eq:ch2_timing_tolerance}
\end{equation}

\subsubsection{Representative Location Construction and Use}
Through~\eqref{eq:ch2_receiver_tolerances}, the preceding bounds on \(\Delta_t^{\max}\) and \(\Delta_\nu^{\max}\) impose admissible limits on the beam-level timing and Doppler differences and thereby constrain the representative-location design. Accordingly, we construct the representative location of beam position \(\ell\) at time \(t\) as
\begin{equation}
\mathbf p_\ell^{\mathrm{rep}}(t)
=
\mathbf c_\ell
+
h_\ell^\star
\frac{\mathbf s(t)-\mathbf c_\ell}
{\left\lVert\mathbf s(t)-\mathbf c_\ell\right\rVert},
\label{eq:ch2_representative_location}
\end{equation}
where \(\mathbf c_\ell\) denotes the center of ground-fixed beam position \(\ell\), \(\mathbf s(t)\) denotes the satellite position at time \(t\), and \(h_\ell^\star\) is the fixed displacement from \(\mathbf c_\ell\) toward the satellite, selected such that~\eqref{eq:ch2_nonnegative_delay}, \eqref{eq:ch2_receiver_tolerances}, and the preceding frequency- and timing-offset bounds are satisfied during the service interval.

Consequently, in the subsequent legacy D2C analysis, the representative location is used in place of individual UE locations to describe the common timing and frequency relations of the entire beam position, while UE-specific effects are retained through the intra-beam differences defined above.
\begin{remark}
The Release 20 (Rel-20) study on Global Navigation Satellite System (GNSS) resilience in NR-NTN considers network-broadcast beam-level reference locations for UE-side precompensation when GNSS information is unavailable or unreliable~\cite{3GPP2026TR38742}. The construction developed here could also provide a basis for this evolution.
\end{remark}

\vspace{-1mm}
\subsection{Unified Scheduling Intervals and Beam Concurrency}
\label{subsec:reference_usi}
\vspace{-1mm}

The satellite-side timing and frequency processing listed in Table~\ref{tab:tb002} for both modes and transmission directions is executed by the same onboard hardware. For the practical legacy D2C implementation, the user-specific propagation parameters in Table~\ref{tab:tb002} are replaced by the representative-location parameters established in Section~\ref{subsec:reference_compensation}. To express the actual execution times on a common hardware timeline, let \(B_{m,\ell,q}^{\mathrm{DL}}\) denote the DL transmit time and \(B_{m,\ell,q}^{\mathrm{UL}}\) denote the UL receive-window start. Accordingly, the four satellite-side hardware times are
\begin{equation}
\begin{aligned}
B_{\mathrm N,\ell,q}^{\mathrm{DL}}
&=B_{\mathrm N,\ell,q}^{\mathrm{UL}}
=T_{\mathrm N,q},\\
B_{\mathrm D,\ell,q}^{\mathrm{DL}}
&=T_{\mathrm D,q}-\tau_{\mathrm D,\ell,q}^{\mathrm{DL}},\\
B_{\mathrm D,\ell,q}^{\mathrm{UL}}
&=T_{\mathrm D,q}+\tau_{\mathrm D,\ell,q}^{\mathrm{UL}}.
\end{aligned}
\label{eq:mode_direction_timing}
\end{equation}
For each mode, beam position, slot, and transmission direction, define the payload execution interval as \(I_{m,\ell,q}^{\beta}=[B_{m,\ell,q}^{\beta},B_{m,\ell,q}^{\beta}+S_{m,q})\), where \(S_{m,q}\) denotes the duration of slot \(q\) in mode \(m\). We remove duplicate start and end times of all payload execution intervals and order the resulting time instants increasingly on the physical time axis as \(e_0<e_1<\cdots<e_H\). We then define the half-open interval between two consecutive time instants as a unified scheduling interval (USI)
\begin{equation}
J_h=[e_h,e_{h+1}),
\qquad
h=0,\ldots,H-1.
\label{eq:ch2_usi}
\end{equation}
\(J_h\) is the \(h\)th USI on the shared hardware. No payload execution interval starts or ends within \(J_h\). Consequently, the active modes, beam positions, and transmission directions remain unchanged throughout \(J_h\) and can change only at \(e_{h+1}\), when the scheduling interval advances from \(J_h\) to \(J_{h+1}\). Each \(I_{m,\ell,q}^{\beta}\) is the union of one or more consecutive USIs. Thus, \(J_h\) provides a common physical time granularity for the subsequent concurrency and occupancy analysis.

With the USI established, we next identify the active beams in each USI and constrain their concurrent use of the shared hardware. Let \(a_{m,\ell,q}^{\beta}\in\{0,1\}\) indicate whether a transmission of mode \(m\) is scheduled at beam position \(\ell\) in slot \(q\) and direction \(\beta\). For USI \(J_h\), define the active beam set as
\begin{equation}
\mathcal A_h=
\left\{
(m,\ell)\ \middle|\
\begin{aligned}
&\exists\,q,\beta:\ a_{m,\ell,q}^{\beta}=1,\\[-1mm]
&J_h\subseteq I_{m,\ell,q}^{\beta}
\end{aligned}
\right\},
\label{eq:ch2_active_beam_set}
\end{equation}
where \((m,\ell)\) represents a mode-specific beam instance at beam position \(\ell\). Each active mode-beam pair \((m,\ell)\) corresponds to one spatial stream in the common lower layer. Hence, \(\lvert\mathcal A_h\rvert\) represents the number of concurrent spatial streams during USI \(J_h\). DL and UL transmissions of the same mode at the same beam position count as one spatial stream. NR-NTN and legacy D2C beams may be active concurrently at the same ground beam position but occupy separate spatial streams. Let \(N_{\mathrm{beam}}^{\max}\) denote the maximum number of concurrent spatial streams supported by the common lower layer. Each USI must then satisfy
\begin{equation}
\left|\mathcal A_h\right|
\leq
N_{\mathrm{beam}}^{\max},
\qquad
h=0,\ldots,H-1.
\label{eq:ch2_beam_concurrency}
\end{equation}

\subsection{MAC Timing Requirements for Dual-Mode Random Access}
\label{subsec:legacy_access}

Unlike the physical-layer analysis of synchronization and reception feasibility in \secref{subsubsec:beam_compensation_feasibility}, this subsection examines whether four-step random-access exchanges in both modes satisfy their MAC timing windows under the unified architecture. NR-NTN accommodates long satellite propagation delays through user-specific UE compensation and the standardized scheduling offset \(K_{\mathrm{offset}}\)~\cite{3GPP2026TS38331}. In contrast, legacy D2C UEs retain terrestrial random-access timing, creating the key challenge of accommodating satellite round-trip propagation, beam-level timing offsets, and shared-hardware scheduling delays within the original MAC timing windows. We therefore establish a MAC timing condition for legacy D2C random access by mapping these physical-layer and shared-hardware constraints to the Msg1--Msg2 exchange.

After transmitting Msg1, a legacy D2C UE must receive Msg2 within the configured response window. Let \(W_{\mathrm{Msg2}}\) denote the window length converted into physical time for the current numerology. For the Rel-15 licensed-spectrum configuration considered here, \(W_{\mathrm{Msg2}}\leq10~\mathrm{ms}\)~\cite{3GPP2020TS38331Rel15}. To obtain a conservative sufficient condition, we require the total delay from Msg1 transmission to Msg2 reception not to exceed this window. This delay comprises the UL propagation of Msg1, Msg1 detection and Msg2 generation, the wait for an available physical downlink control channel (PDCCH) transmission opportunity, and the DL propagation of Msg2. As established in \secref{subsubsec:beam_compensation_feasibility}, the beam-level timing error in each direction is bounded by \(\Delta_t^{\max}\), yielding an aggregate upper bound of \(2\Delta_t^{\max}\). Hence, the Msg2 response timing for legacy D2C must satisfy
\begin{equation}
\begin{aligned}
&\tau_{\mathrm D,\ell,q}^{\mathrm{UL}}
+\tau_{\mathrm D,\ell,q}^{\mathrm{DL}}
+2\Delta_t^{\max}\\
&\qquad\qquad+t_{\mathrm{proc}}+t_{\mathrm{align}}
\leq W_{\mathrm{Msg2}}\leq10~\mathrm{ms},
\end{aligned}
\label{eq:ch2_msg2_response_timing}
\end{equation}
where \(t_{\mathrm{proc}}\) denotes the time required for Msg1 detection and Msg2 generation, while \(t_{\mathrm{align}}\) denotes the wait for an available PDCCH transmission opportunity. The latter depends jointly on the configured PDCCH transmission occasions and the shared-hardware occupancy characterized by the USI model in \secref{subsec:reference_usi}. After transmitting Msg3, the UE starts the contention-resolution timer and waits for Msg4. In Rel-15, this timer can be configured up to \(64~\mathrm{ms}\), and Msg4 must arrive before it expires~\cite{3GPP2020TS38331Rel15,3GPP2020TS38321Rel15}. Both Msg2 and Msg4 timing budgets include satellite round-trip propagation, but the shorter Msg2 response window imposes the tighter MAC timing constraint on initial legacy D2C access.

\section{OpenSat-RAN Architecture}
\label{sec:architecture}
\begin{figure*}[!t]
  \centering
  \includegraphics[width=0.94\textwidth,trim=4mm 15mm 4mm 3mm,clip]{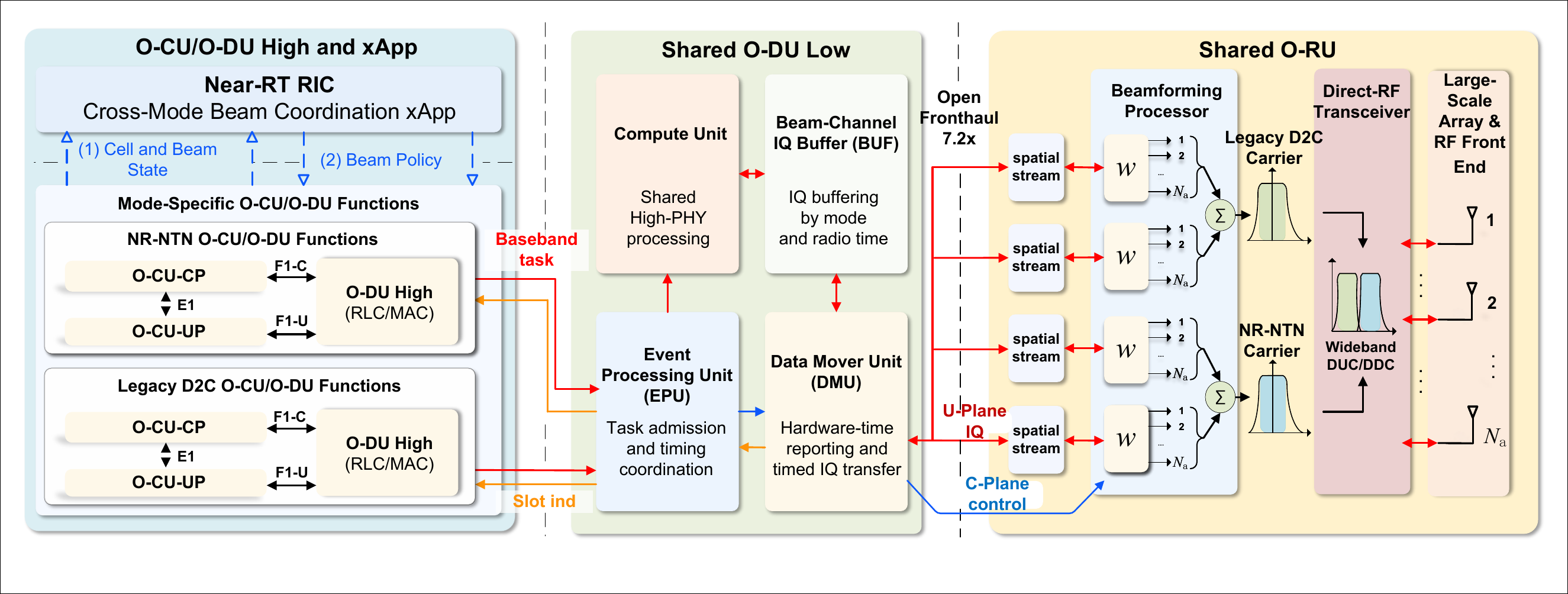}
  \caption{OpenSat-RAN architecture with mode-specific O-CU and O-DU High functions, a Shared O-DU Low, a Shared O-RU, and cross-mode coordination in the near-RT RIC.}
  \label{fig:fg005}

  \vspace{-3mm}
\end{figure*}

Building on the dual-mode transmission mechanisms and feasibility constraints in Section~\ref{sec:transmission_model}, this section develops the OpenSat-RAN architecture. We first translate these analytical results into the functional split, which defines the boundary between mode-specific upper-layer functions and the shared lower layer. We then present the overall architecture in Fig.~\ref{fig:fg005} and detail its components, runtime data and timing flows, USI-based task admission, and multi-timescale coordination.

\subsection{Functional Split for Dual-Mode Operation}
\label{subsec:functional_split}

The dual-mode transmission model and feasibility analysis in Section~\ref{sec:transmission_model} directly guide the OpenSat-RAN functional split. The common array beam relations in Section~\ref{subsec:beam_gate} provide the physical basis for sharing antenna and lower-layer radio-processing resources across the two modes. The unified signal model and beam-level compensation analysis in Sections~\ref{subsec:signal_reference} and~\ref{subsec:reference_compensation} further show that, despite using different compensation parameters and RPs, both modes can reuse a common set of lower-layer timing and frequency processing functions. Section~\ref{subsec:reference_usi} maps their asynchronous transmissions onto a common physical timeline and imposes concurrency constraints on the shared hardware, requiring lower-layer tasks from both modes to be executed and coordinated on this timeline. In contrast, Section~\ref{subsec:legacy_access} shows that the modes follow different random-access timing. Together with the Rel-17-and-beyond NTN functions used by NR-NTN and the Rel-15 protocol stack retained by legacy D2C, this would require a shared MAC to handle two sets of MAC procedures, scheduling logic, and timing relationships within one implementation. Guided by these findings, OpenSat-RAN separates mode-specific and shared functions at the MAC/High-PHY boundary.

Accordingly, OpenSat-RAN assigns a separate O-CU and O-DU High to each mode while sharing the O-DU Low and O-RU. Each O-DU High hosts the radio link control (RLC), the MAC functions, and scheduler of its mode. The Shared O-DU Low performs the common High-PHY processing, whereas the Shared O-RU hosts the Low-PHY and RF. To satisfy the USI concurrency constraints, the Cross-Mode Beam Coordination xApp in the near-real-time (near-RT) RIC coordinates beam resources across the two modes, while the two O-DU High functions perform intra-mode scheduling independently~\cite{ETSI2024E2GAP}. This split preserves independent upper-layer paths while sharing lower-layer processing resources.

\vspace{-2mm}
\subsection{OpenSat-RAN Components}
\label{subsec:architecture_components}
\vspace{-1mm}

\emph{1) O-CU/O-DU High and Cross-Mode xApp:} OpenSat-RAN provides separate O-CU/O-DU function blocks for NR-NTN and legacy D2C. Each block comprises an O-CU and an O-DU High, with the O-CU further divided into an O-RAN Central Unit--Control Plane (O-CU-CP) and an O-RAN Central Unit--User Plane (O-CU-UP). The two blocks independently maintain their protocol states and scheduling. The Cross-Mode Beam Coordination xApp obtains the traffic load and beam-resource state of both blocks over E2 and coordinates beam allocation across the two modes.

\emph{2) Shared O-DU Low:} The Shared O-DU Low comprises an Event Processing Unit (EPU), a Compute Unit, an IQ buffer (BUF), and a Data Mover Unit (DMU). The EPU receives tasks from both mode-specific O-DU High functions, retains their mode-specific parameters, and performs task admission. The Compute Unit executes the shared High-PHY processing, the BUF stores the corresponding IQ data, and the DMU transfers the IQ according to the common hardware time.

\emph{3) Shared O-RU:} The Shared O-RU contains Low-PHY and a Beamforming Processor, together with a Direct-RF Transceiver, a dual-band frequency-division duplex (FDD) front end, and a UPA. Using independently configurable weights, the Beamforming Processor maps each mode-tagged spatial stream to the corresponding antenna channels. The Direct-RF Transceiver interpolates and digitally upconverts or downconverts the two mode-specific signals within a single wideband sampling chain, avoiding separate analog conversion chains for the two modes. The dual-band FDD front end performs filtering and amplification and provides transmit/receive isolation, while the common UPA forms the physical aperture for both modes. The two modes retain their respective carrier and bandwidth configurations, beam weights, and power settings while sharing the preceding O-RU components.

\subsection{Runtime Data and Timing Flows}
\label{subsec:runtime_flows}

\emph{1) Data Flow:} The red paths in Fig.~\ref{fig:fg005} illustrate the complete DL processing chain. Triggered by the timing flow, the corresponding O-DU High generates the required baseband-processing task and submits it to the EPU in the Shared O-DU Low. The Compute Unit in the Shared O-DU Low receives tasks from the EPU and performs shared High-PHY processing to generate IQ samples. At the corresponding radio time, the DMU retrieves these IQ samples from the BUF and forwards them to the Shared O-RU. After Low-PHY processing, let \(\mathbf{s}[n]\in\mathbb C^{N_{\mathrm{s}}\times1}\) collect the \(N_{\mathrm{s}}\) time-domain spatial streams, and let \(N_{\mathrm{a}}\) denote the number of antennas. The Beamforming Processor maps these streams to the antenna-carrier matrix
\begin{equation}
\mathbf X[n]
=
\mathcal W[n]\times_{3}\mathbf s[n]
\in
\mathbb C^{N_{\mathrm{a}}\times2},
\label{eq:ch3_beamforming_mapping}
\end{equation}
where \(n\) is the sample index, and \(\mathcal W[n]\in\mathbb C^{N_{\mathrm{a}}\times2\times N_{\mathrm{s}}}\) is the beamforming weight tensor, whose dimensions correspond to the antennas, the two mode-specific carriers, and the spatial streams, respectively. The operator \(\times_3\) denotes contraction of this tensor with \(\mathbf s[n]\) along the third dimension. The Direct-RF Transceiver then converts each row of the resulting \(\mathbf X[n]\) into a wideband sample stream for the corresponding antenna. The dual-band FDD front end performs filtering and amplification and provides transmit/receive isolation before the common UPA radiates the signal.

\emph{2) Timing Flow:} The OpenSat-RAN timing flow provides periodic timing indications to the mode-specific O-DU High functions to trigger data-flow processing. As illustrated by the orange paths in Fig.~\ref{fig:fg005}, the EPU tracks the common hardware time reported by the DMU and, according to the mode- and direction-specific execution times \(B_{m,\ell,q}^{\beta}\), sends the corresponding timing indication to the appropriate O-DU High, thereby driving it to generate the baseband-processing tasks required for the associated data flow.

The same event times also anchor the Open Fronthaul transmission windows. OpenSat-RAN extends the conventional Open Fronthaul timing model by generalizing its window anchor from \(T_{m,q}\) to the mode- and direction-specific execution time \(B_{m,\ell,q}^{\beta}\). Taking legacy D2C DL as an example, the control-plane (C-Plane) information and user-plane (U-Plane) IQ must depart the DMU within
\begin{equation}
\begin{aligned}
t_{\mathrm{DMU},\ell,q}^{\mathrm{DL},p}
&\in
\bigl[
B_{\mathrm D,\ell,q}^{\mathrm{DL}}-T_{1a,\max}^{p},
B_{\mathrm D,\ell,q}^{\mathrm{DL}}-T_{1a,\min}^{p}
\bigr],
\end{aligned}
\label{eq:ch3_fronthaul_windows}
\end{equation}
where \(p\in\{\mathrm C,\mathrm U\}\) denotes the C-Plane and U-Plane, respectively, \(B_{\mathrm D,\ell,q}^{\mathrm{DL}}\) replaces the conventional Open Fronthaul timing anchor \(T_{\mathrm D,q}\), and the standard \(T_{1a}\) offsets are retained~\cite{ETSI2026OpenFronthaulV1701}. This anchor extension aligns fronthaul delivery with the mode- and direction-specific radio execution times, thereby allowing NR-NTN and legacy D2C to share the same Open Fronthaul timing framework.

\vspace{-1mm}
\subsection{USI-Based Task Admission}
\label{subsec:task_admission}
\vspace{-1mm}

OpenSat-RAN uses the active beam-instance set \(\mathcal A_h\) and the concurrency constraint in~\eqref{eq:ch2_beam_concurrency} to prevent the shared lower layer from exceeding its spatial-stream capacity. The EPU checks this constraint over every USI affected by an incoming baseband-processing request. Only requests satisfying the constraint in all affected USIs proceed to the fronthaul-window feasibility check. For a DL task \(k\), \(t_k^{\mathrm{arr}}\) denotes its arrival time, \(D_k^{\mathrm{DL}}\) denotes the latest DMU departure time of its U-Plane IQ given by the upper endpoint of~\eqref{eq:ch3_fronthaul_windows}, and the \(\widehat C_k\) terms denote the queueing, High-PHY processing, and buffer-transfer delay bounds. The DL admission slack is
\begin{equation}
\begin{aligned}
\sigma_k^{\mathrm{DL}}
&=
D_k^{\mathrm{DL}}-t_k^{\mathrm{arr}}
-(
\widehat C_k^{\mathrm{queue}}
+\widehat C_k^{\mathrm{phy}}
+\widehat C_k^{\mathrm{buf}}
).
\end{aligned}
\label{eq:eq012}
\end{equation}
A nonnegative \(\sigma_k^{\mathrm{DL}}\) indicates that the DL task can complete before its fronthaul deadline and can therefore be admitted. By combining USI-based resource admission with mode-specific fronthaul deadlines, the EPU provides unified admission management for baseband-processing tasks from both modes.

\vspace{-1mm}
\subsection{Multi-Timescale Control and Near-RT RIC Placement}
\label{subsec:control_path}
\vspace{-1mm}

OpenSat-RAN coordinates beam allocation on the near-real-time policy timescale and controls the Shared O-RU on the slot timescale. On the near-real-time policy timescale, the two O-DU High functions report their traffic loads to the near-RT RIC over E2. The Cross-Mode Beam Coordination xApp determines the beam allocation between the two modes, after which each O-DU High performs intra-mode scheduling. The resulting allocation is realized at the Shared O-RU using preconfigured carrier and beamforming parameters.

On the slot timescale, the EPU translates the baseband-processing tasks admitted in Section~\ref{subsec:task_admission} into execution configurations for the Shared O-RU. For legacy D2C, these configurations carry the proposed downlink transmit compensation (\texttt{DL-TX-COMP}) and uplink receive compensation (\texttt{UL-RX-COMP}) information elements, which provide the delay and Doppler parameters derived in Section~II. Using the common onboard hardware clock, the Shared O-RU transmits at \(B_{\mathrm D,\ell,q}^{\mathrm{DL}}\) with Doppler precompensation and opens the receive window at \(B_{\mathrm D,\ell,q}^{\mathrm{UL}}\) with Doppler correction. Meanwhile, NR-NTN follows the standard execution flow without enabling these legacy D2C-specific information elements.

The separation between the policy and execution timescales also provides flexibility in near-RT RIC placement. The EPU and DMU remain onboard because their per-slot timing and compensation functions are subject to stringent real-time requirements. In contrast, the near-RT RIC operates at a slower policy timescale and may be deployed onboard or on the ground according to feeder-link availability and the placement tradeoffs \cite{ORAN2025NTN,Baranda2025ORANNTN,Baena2026SpaceORAN}.

\vspace{-2mm}
\section{Prototype Implementation}
\label{sec:prototype}
\vspace{-1mm}

\begin{figure*}[t]
  \centering
  \includegraphics[width=0.88\textwidth,trim=3mm 3.5mm 3mm 3.5mm,clip]{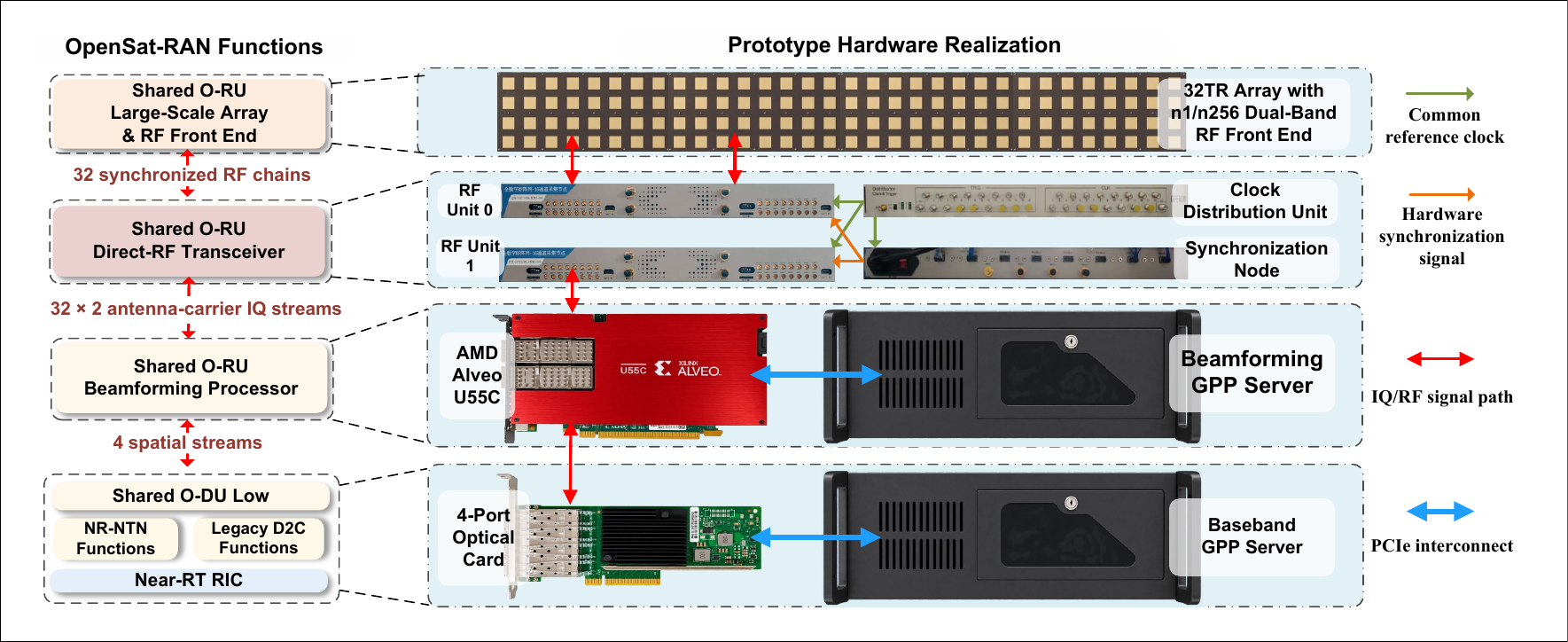}
  \caption{Functional deployment of the OpenSat-RAN Prototype.}
  \label{fig:prototype_hardware_mapping}
  \vspace{-3mm}
\end{figure*}

To validate the proposed OpenSat-RAN architecture, we developed a hardware prototype supporting four spatial streams with a 32TR antenna array. \figref{fig:prototype_hardware_mapping} maps the OpenSat-RAN functions described in Section~\ref{sec:architecture} to their corresponding prototype implementations. The mode-specific O-CU/O-DU High functions, the Cross-Mode Beam Coordination xApp, and the Shared O-DU Low are implemented on a general-purpose processor (GPP) platform, whereas the Shared O-RU functions are distributed across a dedicated beamforming GPP server and the RF units. We next describe the implementation along the downlink processing path.

The baseband GPP server, equipped with an Intel Xeon Platinum 8375C processor and 64 GB of memory, provides a common CPU and memory platform for the two mode-specific O-DU High instances and the shared lower-layer software. Within this server, a shared worker-core pool and shared-memory buffer implement common baseband processing and IQ storage for both modes. To expedite prototype validation, we deliver the buffered time-domain IQ samples to the Shared O-RU over a custom optical IP link operating at 30.72 MSps, instead of using the frequency-domain IQ interface specified by Open Fronthaul 7.2x.

Within the Shared O-RU, the time-domain data streams are delivered to the beamforming GPP server equipped with an AMD Alveo U55C Data Center Accelerator Card, on which the digital beamforming operation in~\eqref{eq:ch3_beamforming_mapping} with $N_s=4$ spatial streams and $N_a=32$ antenna channels is performed. The resulting 32 streams are subsequently distributed over separate optical links to RF units.

These signals are subsequently forwarded to the Direct-RF Transceiver module. This module is implemented on two RF processing boards, each integrating two AMD Zynq UltraScale+ RFSoC ZU47DR chips, to realize the 32 RF chains required by the common array, with each chip supporting up to eight RF chains. For each RF chain, the module digitally combines the NR-NTN and legacy D2C carriers and performs digital upconversion to generate the 2110-2200 MHz DL RF signals. To maintain time alignment across the 32 RF chains, a synchronization node derives hardware synchronization signals from the common reference clock supplied by a clock distribution unit and aligns the DAC and ADC sampling instants across the four chips.

The RF signals are delivered to the common 32TR antenna array, which performs amplification, filtering, transmit/receive isolation, and signal radiation. The common 32TR antenna array comprises two horizontally assembled $4\times16$ dual-layer patch-array panels, each providing 16 TR channels. Within each panel, every TR channel drives four vertically arranged left-hand circularly polarized antenna elements with 68 mm inter-element spacing. The associated RF front end integrates a band-pass filter, a programmable-gain amplifier, and a duplexer that separates the 2110-2200 MHz DL signals from the 1920-2010 MHz UL signals while providing transmit/receive isolation exceeding 43 dB. The same hardware chain is reused in the UL with the signal flow reversed, and the corresponding description is omitted for brevity.

\section{Evaluation}
\label{sec:evaluation}

\begingroup
\setlength{\textfloatsep}{8pt plus 2pt minus 2pt}
\setlength{\dbltextfloatsep}{8pt plus 2pt minus 2pt}
\setlength{\floatsep}{6pt plus 2pt minus 2pt}
\setlength{\dblfloatsep}{6pt plus 2pt minus 2pt}

This section experimentally validates the OpenSat-RAN prototype in terms of dual-mode signal transmission, access and connectivity, and resource sharing. Waveform experiments verify mode-specific timing and frequency compensation for NR-NTN and legacy D2C, while access and transmission experiments demonstrate initial access and concurrent connectivity on shared hardware. Resource-pooling and concurrent-traffic experiments further quantify the gains in reliability, hardware cost, and processing efficiency enabled by shared baseband and radio resources.

  \vspace{-3mm}
\subsection{Experimental Setup}
\label{subsec:evaluation_setup}
  \vspace{-1mm}

The experimental setup comprises the OpenSat-RAN prototype described in Section~\ref{sec:prototype}, two UE platforms for NR-NTN and legacy D2C, respectively, and two channel emulators, one for each UE platform. \figref{fig:ch7_ue_platforms} shows the outdoor test environment, the implemented OpenSat-RAN prototype, and the hardware configurations of the two UE platforms. The NR-NTN UE is implemented in software on a GPP with an external RF module. The legacy D2C UE uses a commercial Rel-15 Quectel cellular module. Because placing the channel emulators on the base station (BS) side would require 32-channel emulation, each emulator is instead placed in the corresponding UE-side RF chain. Table~\ref{tab:ch7_radio_configuration} summarizes the system configuration. The two modes share the same 32TR antenna array in the prototype. Using the center frequencies in Table~\ref{tab:ch7_radio_configuration} and the beam-radius scaling described in Section~\ref{subsec:beam_gate}, the legacy D2C-to-NR-NTN 3-dB beam-radius ratios are approximately \(1.033\) for the uplink and \(1.030\) for the downlink, both close to unity. We therefore use a one-to-one mapping between the beam positions of the two modes in the experiments.

\begin{figure}[!t]
  \centering
  \begingroup
  \captionsetup[subfloat]{farskip=0pt,captionskip=2pt,nearskip=0pt}
  \subfloat[Outdoor test environment]{\includegraphics[width=0.96\columnwidth,trim=18bp 18bp 18bp 18bp,clip]{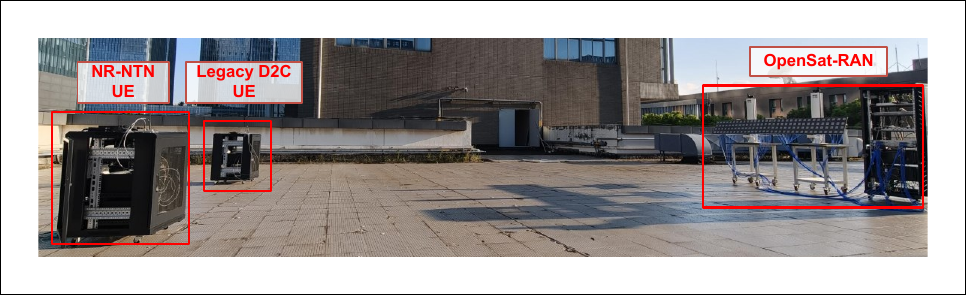}}\\[0.4ex]
  \subfloat[Implemented OpenSat-RAN prototype]{\includegraphics[width=0.96\columnwidth,trim=18bp 18bp 18bp 18bp,clip]{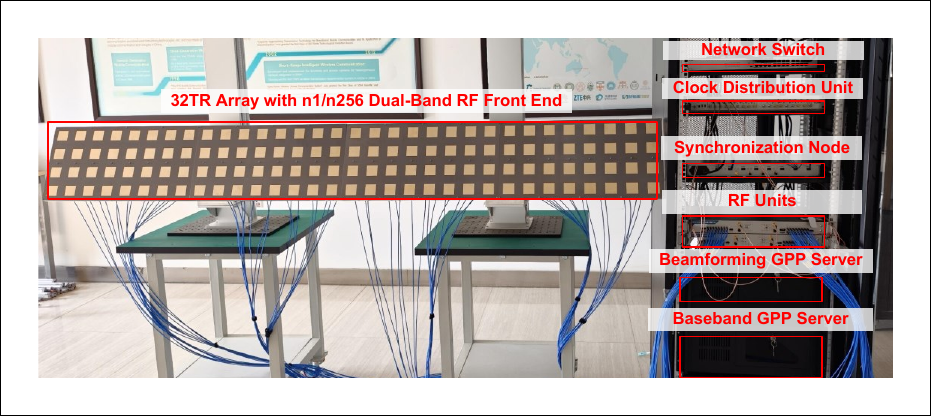}}\\[0.4ex]
  \subfloat[NR-NTN UE platform]{\includegraphics[height=0.44\columnwidth,trim=18bp 18bp 18bp 18bp,clip]{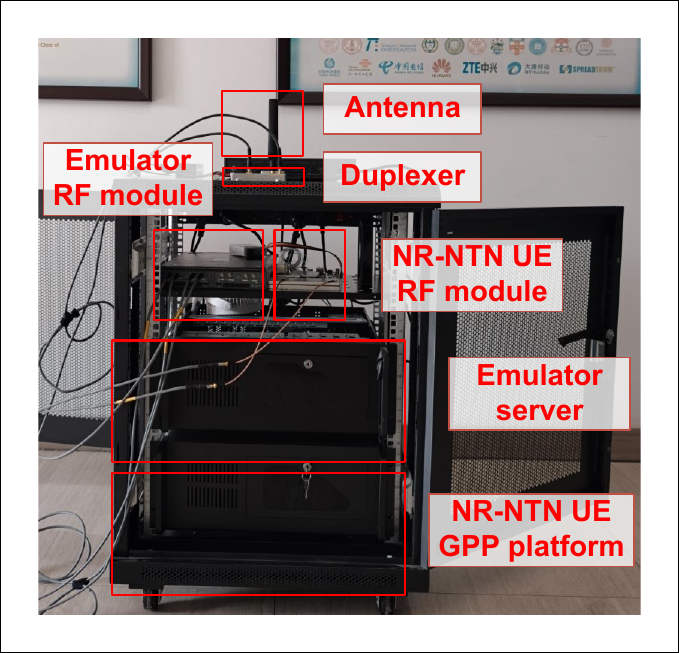}}
  \hfill
  \subfloat[Legacy D2C UE platform]{\includegraphics[height=0.44\columnwidth,trim=18bp 18bp 18bp 18bp,clip]{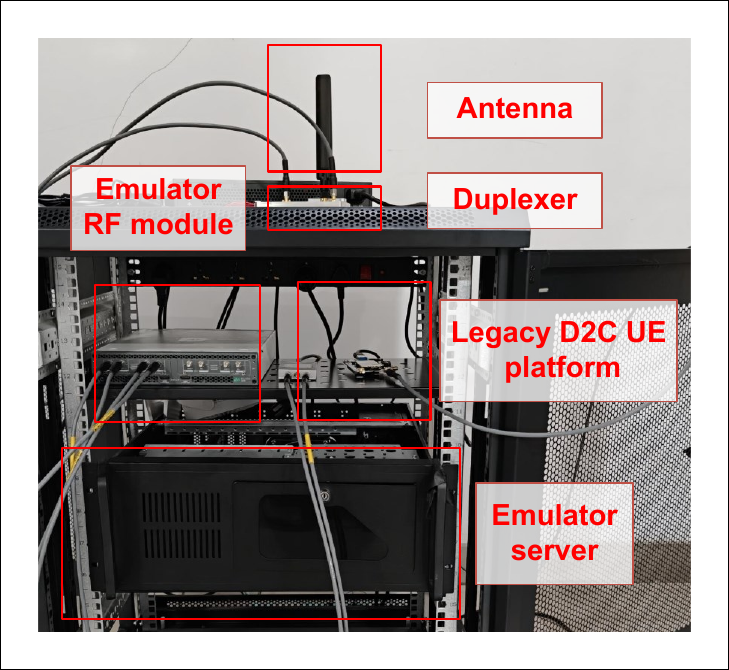}}
  \endgroup
  \caption{Experimental setup and hardware platforms. (a) Outdoor test environment. (b) Implemented OpenSat-RAN prototype. (c) NR-NTN UE platform. (d) Legacy D2C UE platform.}
  \label{fig:ch7_ue_platforms}
  \vspace{-2mm}
\end{figure}

\begin{table}[!t]
  \centering
  \caption{Prototype Experimental Configuration~\cite{3GPP2025TS381015,3GPP2025TS381011}}
  \label{tab:ch7_radio_configuration}
  \footnotesize
  \setlength{\tabcolsep}{3pt}
  \renewcommand{\arraystretch}{1.08}
  \begin{tabular}{@{}
    >{\raggedright\arraybackslash}p{0.34\columnwidth}
    >{\centering\arraybackslash}p{0.30\columnwidth}
    >{\centering\arraybackslash}p{0.30\columnwidth}@{}}
    \toprule
    \textbf{Parameter} & \textbf{NR-NTN} & \textbf{Legacy D2C} \\
    \midrule
    Operating band & n256 & n1 \\
    DL center frequency & 2183.420 MHz & 2120.510 MHz \\
    UL center frequency & 1993.420 MHz & 1930.510 MHz \\
    Resource blocks & 51 & 106 \\
    Subcarrier spacing & 30 kHz & 15 kHz \\
    IQ sampling rate & 30.72 MSps & 30.72 MSps \\
    Impairment evolution & static & static \\
    One-way RF-path delay & 3.390 ms & 3.390 ms \\
    DL / UL frequency offset & 40.998 / 37.431 kHz & 39.817 / 36.249 kHz \\
    \bottomrule
  \end{tabular}
  \vspace{-1mm}
\end{table}

\vspace{-1mm}
\subsection{Dual-Mode Signal Transmission}
\label{subsec:waveform_experiments}
\vspace{-1mm}

Using the DL and UL time-domain waveforms captured at the BS and UE, \figref{fig:ch7_timing_alignment} experimentally demonstrates that OpenSat-RAN supports two distinct RP timing relations on the same hardware platform. Under the configured one-way propagation delay, NR-NTN is aligned to the payload-side RP, whereas legacy D2C is aligned to the UE-side RP, validating the mode-specific timing compensation within the unified transmission framework.
To show that the proposed OpenSat-RAN framework supports the operating bands and DL frequency synchronization of both modes, \figref{fig:ch7_carrier_combination} compares the composite spectra before and after propagation. Before propagation, transmitter-side precompensation shifts the legacy D2C n1 carrier by \(-39.817\)~kHz, whereas the NR-NTN n256 carrier is transmitted without transmitter-side precompensation. After propagation, the n1 carrier returns to its nominal frequency, while the n256 carrier exhibits the propagation-induced frequency offset, which is subsequently corrected by the NR-NTN UE.

\begin{figure}[!t]
  \centering
  \subfloat[NR-NTN payload-side alignment]{\includegraphics[width=0.48\columnwidth]{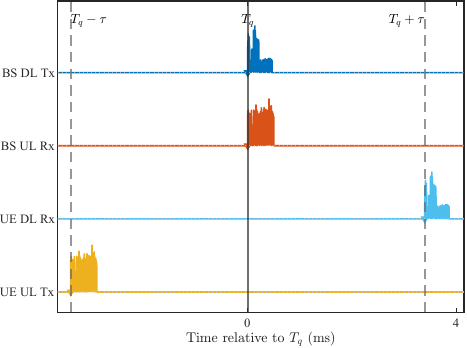}}
  \hfill
  \subfloat[Legacy D2C UE-side alignment]{\includegraphics[width=0.48\columnwidth]{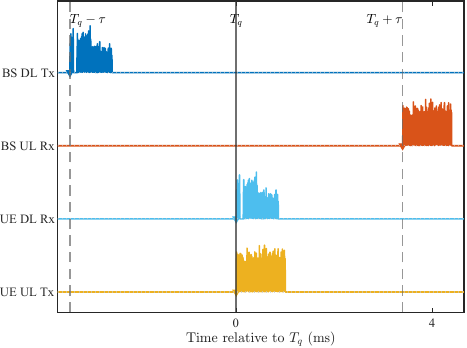}}
  \caption{Dual-mode time-domain waveform alignment.}
  \label{fig:ch7_timing_alignment}
  \vspace{-3mm}
\end{figure}

\begin{figure}[!htbp]
  \centering
  \includegraphics[width=0.76\columnwidth]{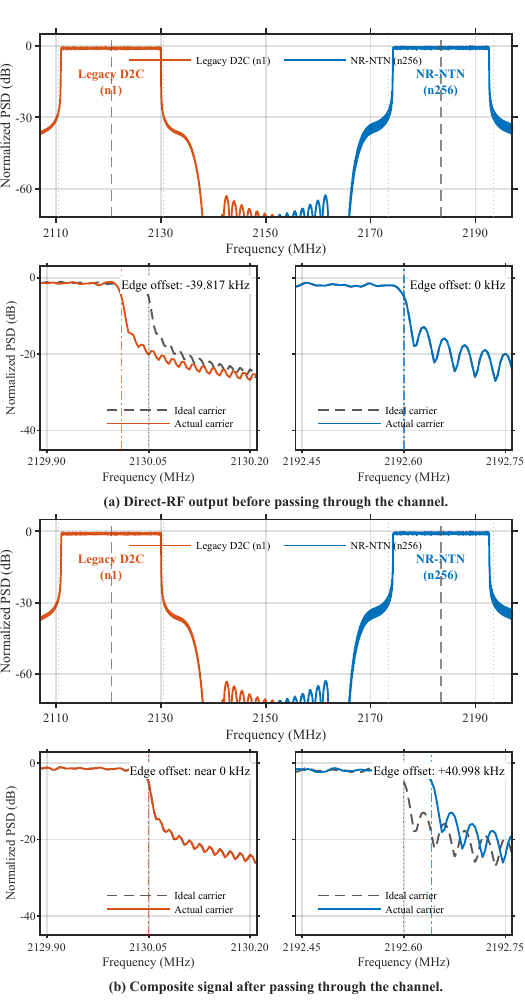}
  \caption{Dual-carrier spectra before and after the configured channel.}
  \label{fig:ch7_carrier_combination}
  \vspace{-3mm}
\end{figure}

\figref{fig:ch7_cfo_compensation} and \figref{fig:ch7_cfo_compensation_legacy} respectively show the NR-NTN and legacy D2C physical downlink shared channel (PDSCH) constellations at four processing stages, comparing their DL frequency compensation within the unified framework. For NR-NTN, no frequency precompensation is applied at the transmitter, so the first two constellations remain essentially unchanged. The uncompensated propagation-induced frequency offset severely disperses the constellation, which is subsequently restored by frequency compensation at the UE. In contrast, legacy D2C applies primary frequency precompensation at the transmitter. Before propagation, the signal contains the frequency shift introduced by transmitter-side precompensation, which rotates symbols and disperses the constellation. After propagation, the precompensation offsets most of the propagation-induced frequency shift, leaving a frequency error that forms concentric rings and is ultimately corrected at the receiver. Together, these results validate that the OpenSat-RAN prototype implements complete DL frequency synchronization for both modes within a unified framework, with compensation performed primarily at the UE for NR-NTN and through BS-side precompensation followed by correction of the remaining frequency error at the UE for legacy D2C.

\begin{figure}[!t]
  \centering
  \begingroup
  \captionsetup[subfloat]{farskip=0pt,captionskip=2pt,nearskip=0pt}
  \subfloat[Before Tx compensation]{\includegraphics[width=0.42\columnwidth]{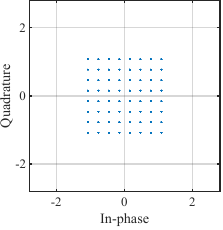}}
  \hspace{0.04\columnwidth}
  \subfloat[After Tx compensation]{\includegraphics[width=0.42\columnwidth]{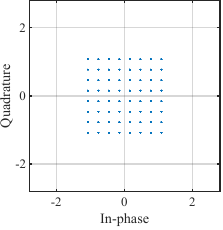}}\\[0.2ex]
  \subfloat[After channel]{\includegraphics[width=0.42\columnwidth]{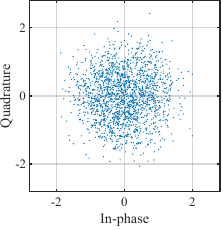}}
  \hspace{0.04\columnwidth}
  \subfloat[After Rx compensation]{\includegraphics[width=0.42\columnwidth]{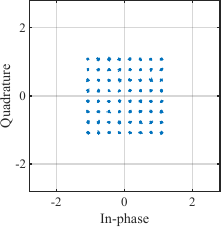}}
  \endgroup
  \caption{NR-NTN DL PDSCH constellations at four stages.}
  \label{fig:ch7_cfo_compensation}
    \vspace{-3mm}
\end{figure}

\begin{figure}[!t]
  \centering
  \begingroup
  \captionsetup[subfloat]{farskip=0pt,captionskip=2pt,nearskip=0pt}
  \subfloat[Before Tx compensation]{\includegraphics[width=0.42\columnwidth]{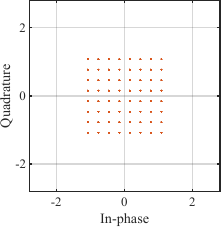}}
  \hspace{0.04\columnwidth}
  \subfloat[After Tx compensation]{\includegraphics[width=0.42\columnwidth]{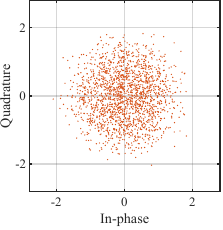}}\\[0.2ex]
  \subfloat[After channel]{\includegraphics[width=0.42\columnwidth]{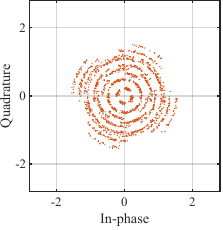}}
  \hspace{0.04\columnwidth}
  \subfloat[After Rx compensation]{\includegraphics[width=0.42\columnwidth]{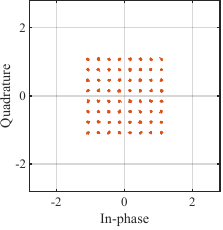}}
  \endgroup
  \caption{Legacy D2C DL PDSCH constellations at four stages.}
  \label{fig:ch7_cfo_compensation_legacy}
\end{figure}

\subsection{Dual-Mode Access and Connectivity}
\label{subsec:dual_mode_connectivity}

To evaluate initial access and concurrent dual-mode connectivity, we conduct an experiment in which both UEs start from a disconnected state and complete initial access under their respective configured delay and frequency offsets. For legacy D2C, successful access confirms that, under the tested delay and frequency offsets, the DL synchronization and Msg1 detection conditions in~\eqref{eq:ch2_receiver_tolerances} and the Msg2 response timing condition in~\eqref{eq:ch2_msg2_response_timing} can be satisfied simultaneously on the prototype. The UEs then simultaneously conduct end-to-end packet transmission through OpenSat-RAN. 
\figref{fig:ch7_ping_rtt} shows the round-trip times (RTTs) measured during concurrent transmission, confirming that OpenSat-RAN maintains concurrent end-to-end IP connectivity for both modes on the shared hardware and processing platform while satisfying their respective access timing requirements.

\begin{figure}[t]
  \centering
  \includegraphics[width=0.82\columnwidth]{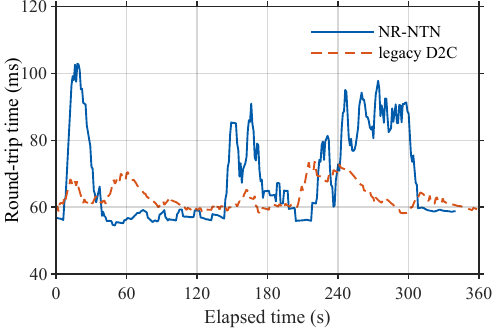}
  \caption{Measured RTTs of the NR-NTN and legacy D2C UEs.}
  \label{fig:ch7_ping_rtt}
    \vspace{-3mm}
\end{figure}

\vspace{-1mm}
\subsection{Dual-Mode Resource Pooling}
\label{subsec:pooling_gain}
\vspace{-1mm}

As described in Section~\ref{sec:architecture}, the EPU in the Shared O-DU Low jointly admits High-PHY tasks from both modes according to~\eqref{eq:eq012} and dispatches them to a common pool of Compute Units, thereby realizing dual-mode baseband resource pooling. To quantify its benefits, we compare the \textit{Shared pool} mechanism in OpenSat-RAN with three baselines under identical task arrivals and total processing capacity in \figref{fig:ch7_resource_pooling}. \textit{Static partitioning} reserves a fixed number of Compute Units for each mode and prohibits cross-mode sharing. \textit{Dynamic borrowing} allows either mode to use idle Compute Units assigned to the other but incurs cross-mode resource-reassignment overhead. \textit{Ideal sharing} assumes that all Compute Units can be accessed instantaneously by either mode without additional overhead. The load factor is defined as the ratio of the aggregate processing demand to the available processing capacity during overlapping traffic bursts. A task is counted as failed if it cannot be completed before its deadline. As shown in \figref{fig:ch7_resource_pooling}, the shared pool consistently approaches ideal sharing as the load increases and substantially reduces the task failure rates of static partitioning and dynamic borrowing. It also eliminates task failures with fewer Compute Units. These results demonstrate that OpenSat-RAN can use the idle processing capacity of one mode to accommodate traffic bursts in the other, thereby improving baseband resource utilization.

\begin{figure}[!t]
  \centering
  \includegraphics[width=\columnwidth]{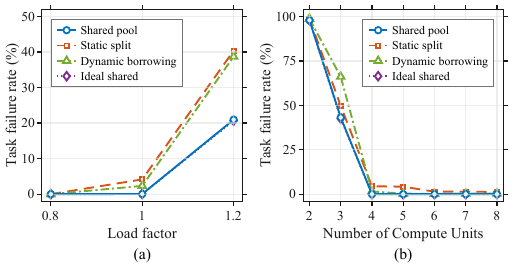}
  \vspace{-6.2mm}
  \caption{Task failure rates versus (a) load factor and (b) the number of Compute Units.}
  \label{fig:ch7_resource_pooling}
    \vspace{-3mm}
\end{figure}

\figref{fig:ch7_hardware_cost} quantifies the hardware implementation advantages of the unified dual-mode design of OpenSat-RAN by comparing three implementation schemes: \textit{Mode-Dedicated}, \textit{Shared O-RU with Static O-DU Low}, and \textit{OpenSat-RAN}. The Mode-Dedicated implementation provisions separate O-DU Low and O-RU processing chains for the two modes. The Shared O-RU with Static O-DU Low implementation uses a common multiband O-RU but statically reserves O-DU Low compute resources for each mode. OpenSat-RAN further pools the O-DU Low compute resources. Based on publicly available commercial off-the-shelf hardware prices~\cite{dell_r760,amd_u55c,amd_zcu216,avnet_qorvo_frontend,southwest_array,ettus_octoclock} and engineering build-up estimates~\cite{nasa_cost_handbook}, the cost of the mode-dedicated implementation is normalized to 100\%. Sharing the O-RU eliminates duplicate beamforming platforms, Direct-RF hardware, RF front ends, and antenna arrays, reducing the cost to 61.7\%. Building on the preceding resource-pooling experiment, OpenSat-RAN allows either mode to reuse idle O-DU Low compute resources, thereby meeting the same task failure rate target with less provisioned compute capacity and further reducing the total cost to 51.0\%. OpenSat-RAN therefore reduces the estimated prototype hardware cost by 49.0\% relative to the mode-dedicated implementation and by approximately 17.3\% relative to the shared O-RU implementation. Moreover, the reduction in required hardware translates into a smaller physical footprint, enabling a more compact deployment of the dual-mode system.

\begin{figure}[!t]
  \centering
  \includegraphics[width=\columnwidth]{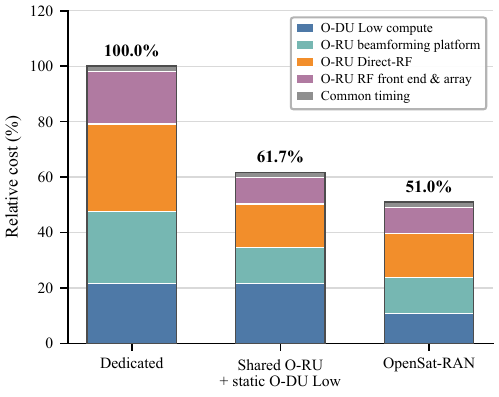}
  \caption{Relative prototype hardware costs.}
  \label{fig:ch7_hardware_cost}
    \vspace{-3mm}
\end{figure}

\subsection{Concurrent Dual-Mode Traffic Processing}
\label{subsec:concurrent_processing}

\begin{figure}[!t]
  \centering
  \includegraphics[width=0.92\columnwidth,trim=2mm 6mm 2mm 2mm,clip]{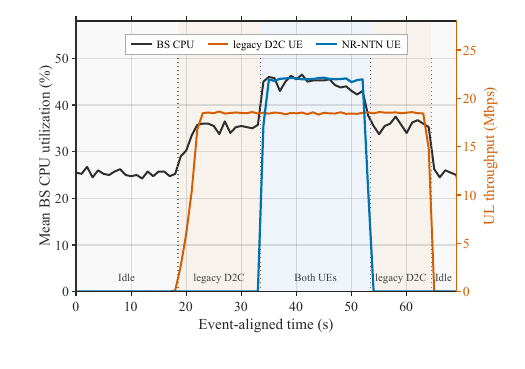}
  \caption{Average CPU utilization of the BS worker cores and the UL throughputs of the legacy D2C and NR-NTN UEs.}
  \label{fig:ch7_cpu_throughput_correlation}
    \vspace{-3mm}
\end{figure}

To verify that the shared baseband platform can support concurrent dual-mode traffic while maintaining the throughput of each mode, we sequentially activate and deactivate UL traffic in the two modes. As shown in \figref{fig:ch7_cpu_throughput_correlation}, the system undergoes five stages: idle, legacy D2C only, concurrent dual-mode operation, legacy D2C only, and idle again. During their active periods, the UL PUSCH throughputs of legacy D2C and NR-NTN remain stable at approximately 18~Mbps and 22~Mbps, respectively. In particular, activating NR-NTN traffic causes no noticeable degradation in legacy D2C throughput. Meanwhile, the average CPU utilization of the BS worker cores rises from approximately 25\% when idle to 35\% with only legacy D2C active and further to 45\% during concurrent dual-mode operation, before decreasing stepwise as the two traffic flows stop in sequence. The stable throughput of both modes, together with CPU utilization that tracks the processing load, demonstrates that the shared baseband platform can concurrently support NR-NTN and legacy D2C traffic using the same compute resources.

\FloatBarrier
\endgroup

\section{Conclusion}
\label{sec:conclusion}

In this paper, we proposed a novel OpenSat-RAN method to integrate NR-NTN and legacy D2C on a shared satellite platform through a unified transmission framework. 
We developed a dual-mode analysis that characterized frequency-dependent beam-position scaling, linked RPs and compensation to UE capabilities, and derived beam-level feasibility conditions for legacy D2C, USI concurrency constraints, and random-access timing requirements. 
Guided by this analysis, we designed the OpenSat-RAN architecture to separate mode-specific O-CU/O-DU High functions from shared O-DU Low/O-RU processing and enable dual-mode execution through mode- and direction-specific fronthaul timing, USI-based task admission, and cross-mode beam coordination.
To validate OpenSat-RAN, we implemented its shared lower-layer path and built an end-to-end testbed with GPP-based NR-NTN and commercial Rel-15 legacy D2C UEs. 
Experiments verified timing and frequency compensation, dual-carrier Direct-RF transmission, legacy D2C initial access, and concurrent connectivity. 
Concurrent UL throughputs remained stable at approximately 18 and 22~Mbps for legacy D2C and NR-NTN, respectively. The shared compute pool approached ideal sharing and reduced task failures, while estimated hardware cost was 49\% below a mode-dedicated implementation. These results demonstrate practical dual-mode satellite access with independent protocols, pooled lower-layer resources, and substantially less duplicated hardware.

  \vspace{-3mm}

\bibliographystyle{IEEEtran}
\bibliography{references}
\end{document}